\documentclass[letterpaper,twocolumn,10pt]{article}
\usepackage{usenix-2020-09} 

\usepackage{graphicx}
\usepackage{booktabs}
\usepackage{amsmath,amssymb}
\usepackage{subcaption}
\usepackage{xspace}
\usepackage{xcolor}
\usepackage{pifont}

\usepackage{xurl}

\usepackage[capitalize,noabbrev]{cleveref}

\newcommand{\sys}{\texttt{MonoKV}\xspace}
\newcommand{\para}[1]{\noindent\textbf{#1}}

\begin{document}

\date{}
\title{\sys: A SuperPOD-Native Unified KVCache Pool for Efficient LLM Serving}

\author{
    {\rmfamily
      Chengru~Yang\textsuperscript{1,2,*} \quad
      Yinhe~Chen\textsuperscript{1,2,*} \quad
      Youhui~Bai\textsuperscript{1} \quad
      Ning~Zhao\textsuperscript{2} \quad
      Chengjie~Tang\textsuperscript{3,4}
    }\\[2pt]
    {\rmfamily
      Xingye~You\textsuperscript{1} \quad
      Yuhang~Wang\textsuperscript{1} \quad
      Zewen~Jin\textsuperscript{1} \quad
      Guoyu~Wang\textsuperscript{1} \quad
      Biao~Wang\textsuperscript{2}
    }\\[2pt]
    {\rmfamily
      Pengcheng~Wang\textsuperscript{2} \quad
      Chen~Sun\textsuperscript{2} \quad
      Xia~Zhu\textsuperscript{2} \quad
      Zhe~Chen\textsuperscript{2} \quad
      Cheng~Li\textsuperscript{1,3}
    }\\[6pt]
    \textsuperscript{1}University of Science and Technology of China \qquad \textsuperscript{2}Huawei \\[2pt] \textsuperscript{3}Institute of Artificial Intelligence, Hefei Comprehensive National Science Center\\[2pt] \textsuperscript{4}Shanxi University \\[3pt]
    {\small \textsuperscript{*}Equal contribution.}
}

\maketitle

\begin{abstract}
LLM serving increasingly depends on effective KVCache capacity to retain reusable context and sustain concurrent requests.
Existing systems maintain two host memory pools for distributed prefix caching and decoding-local offloading.
Separate storage and control duplicate KV, discard reusable generated states, and leave scheduling with incomplete information about KV placement and available capacity.

We present \sys, a SuperPOD-native unified KVCache pool across prefill and decode workers.
It exploits the fabric's low cross-node access latency to make shared host memory practical on the decode critical path.
Its data management unifies prefix reuse and sparse retrieval over shared pages and promotes full decode-generated pages in place for reuse.
Two-tier metadata separates global prefix indexing from per-node physical mappings, keeping router coordination off the per-step decode path.
Building on these mappings, a device-driven engine manages HBM caching and gathers sparse KV directly within static execution graphs.
The unified control plane uses the same global metadata to coordinate routing and placement by locality, capacity, and load, deferring decode assignment until prefill completes.
We implement \sys atop SGLang on an Ascend 910C SuperPOD.
On two multi-turn workloads under identical hardware and memory budgets, \sys retains up to $2.13\times$ as much unique primary KV and achieves up to $2.90\times$ the output throughput of Mooncake~\cite{mooncake} combined with HiSparse~\cite{hisparse}, while reducing mean time to first token by up to 71.5\%.
\end{abstract}
\section{Introduction}
\label{sec:intro}

The key-value cache (KVCache) plays an increasingly important role in large language model (LLM) serving by linking memory capacity to both computation reuse and request concurrency~\cite{sglang,vllm}.
Prefill constructs KVCache from the input prompt, and decoding reads and extends it while generating tokens.
The two phases have distinct latency objectives, measured by Time-to-First-Token (TTFT) and Time-Per-Output-Token (TPOT), and are often disaggregated for independent provisioning~\cite{distserve,splitwise}.
Requests sharing a prefix can reuse its KV states, trading memory for reduced prefill computation and lower TTFT~\cite{cachedattention,pensieve,mooncake}.
As contexts and concurrency grow, effective KV capacity determines how much reusable context can be retained and how many active requests can be served.

To expand this capacity beyond accelerator HBM, existing systems offload KV to host DRAM~\cite{strata, infinigen}.
For prefill, distributed prefix caches pool host DRAM across prefill (P) and decode (D) nodes to retain reusable KV, allowing matched prefixes to be loaded into HBM instead of recomputed~\cite{mooncake}.
For decoding, sparse offloading stores each active request's full KV in the D node's local host DRAM, retains frequently accessed entries in a bounded HBM cache, and loads entries selected by sparse attention~\cite{deepseek-v32} from local DRAM into HBM when they are not already cached~\cite{hisparse,echo}.
This separation reflects the access costs of conventional clusters with NVLink, PCIe, and RDMA.
Bulk prefix loads amortize transport overhead, but scattered reads on every decode layer repeatedly incur transfer setup and synchronization costs.
Keeping active KV local therefore protects TPOT, even when reusable prefixes reside in a distributed pool.

SuperPODs change this trade-off by extending a unified scale-up fabric and global memory addressing across servers~\cite{cloudmatrix384}.
Our measurements show that device-initiated scattered reads from remote host DRAM are $7$ to $33\times$ faster than the tested RDMA path, with remote latency within $1.07\times$ of local latency at 16K tokens.
This brings remote KV fetch latency below the computation time of a single sparse attention layer, making it easier to hide transfer latency by overlapping data movement with independent computation.
Prefill and decoding can therefore share the same KV pages in place, eliminating the need to maintain a full private KV copy for each active request on its decode node.

However, directly migrating a stack combining Mooncake~\cite{mooncake} and HiSparse~\cite{hisparse} to a SuperPOD retains their separate pools and controllers.
In this architecture, prompt KV is duplicated across pools, while fixed quotas and independent reservations strand capacity.
One pool can evict useful KV or block admission while capacity remains available in another.
KV generated during decoding is discarded at completion, forcing later requests to recompute prior outputs.
Separate routing and storage metadata further obscure the joint state of KV placement, free memory, and worker load.
The resulting loss of reuse and capacity creates redundant computation and avoidable waiting.
Exploiting the new fabric therefore requires a unified organization that shares KV across phases and requests under coordinated resource management.

Realizing this organization requires more than globally addressable memory.
A shared pool must reconcile block-level prefix reuse with token-level sparse access while supporting concurrent KV growth and safe memory reclamation across nodes.
Latency-sensitive scattered reads must avoid host orchestration and handle changing cache misses within static device graphs, whose fixed shapes and addresses constrain input-dependent access patterns~\cite{dittocache}.
Shared capacity also couples task placement with data placement, making locality, load balance, and write headroom interdependent~\cite{preble, llumnix}.
These challenges call for coordinated KV management, device execution, and request scheduling to turn aggregate host DRAM into usable serving capacity.

We present \sys, a SuperPOD-native unified KVCache pool for prefill and sparse decoding.
\sys pools host memory across prefill and decode workers, allowing both phases to access the same primary KV pages over the SuperPOD fabric.
Its data management uses a unified page abstraction for prefix reuse and sparse retrieval and promotes full decode-generated pages in place for subsequent reuse.
A two-tier metadata design separates global prefix indexing and page allocation from per-node physical address mappings, keeping router coordination off the per-step decode path.
Building on this shared representation, a device-driven transfer and execution engine resolves global KV addresses and combines HBM cache management, miss compaction, and balanced KV gathers within static execution graphs.
It fetches only actual cache misses without CPU synchronization and aggregates bandwidth across local and remote hosts.
The unified control plane maintains the same global KV metadata alongside request scheduling, coordinating request routing and KV placement according to locality, memory capacity, and worker load, while deferring decode assignment until prefill completes.

We implement \sys atop SGLang~\cite{sglang} on an Ascend 910C SuperPOD and evaluate GLM-5.2~\cite{glm52} on AgentX~\cite{agentx} and closed-loop Open-SWE v2.0~\cite{ahmad-etal-2026-open, nvidia2026openswetraces} workloads with context lengths up to 256K tokens.
In full-pool steady state on six nodes with 3~TB of host DRAM and identical memory budgets and batch limits, \sys retains $2.09$ to $2.13\times$ as much unique primary KV as Mooncake combined with HiSparse.
It delivers $1.96$ to $2.90\times$ the output throughput and reduces mean TTFT by 62.7\% to 71.5\% and P99 TTFT by up to 94.0\%.
\sys sustains $2.10$ to $3.24\times$ the baseline active decode batch sizes with a 4.5\% to 9.1\% increase in mean TPOT and no decode-capacity waiting during either run.
Scaling hardware and client load to eight nodes preserves these gains and achieves 99.4\% output throughput scaling efficiency.
\section{Background and Motivation}
\label{sec:background}

\subsection{LLM Serving and KVCache}
\label{sec:bg-llm}

Autoregressive LLM inference executes in two phases with contrasting resource profiles.
The \emph{prefill} phase processes the entire input prompt in parallel to emit the first token; it is compute-bound and primarily determines Time-to-First-Token (TTFT).
The \emph{decode} phase generates subsequent tokens sequentially while reusing cached key-value states (\emph{KVCache}) from prior tokens; because each step reads the full history to produce a single token, decode is memory-bandwidth and HBM-capacity bound, governing Time-Per-Output-Token (TPOT).
To eliminate interference between these phases, production serving systems widely adopt \emph{prefill-decode (PD) disaggregation}~\cite{distserve,splitwise,mooncake}, placing prefill and decode instances on separate nodes for independent scaling and transferring the KVCache from prefill to decode before decoding.

Despite PD disaggregation, long-context workloads such as multi-turn conversations, agentic workflows, and long-document analysis place intense pressure on both sides.
On prefill instances, processing long prompts incurs heavy compute overhead, inflating TTFT and consuming substantial accelerator cycles.
On decode instances, the KVCache footprint grows linearly with sequence length and concurrency, quickly exhausting on-device HBM capacity; this limits the sustainable decode batch size, underutilizes compute units, and caps overall serving throughput.
To break through both the compute bottleneck in prefill and the HBM capacity wall in decode, modern long-context serving relies on two complementary forms of host-memory KVCache offloading: \emph{prefix caching} for prefill and \emph{sparse offloading} for decode.

\subsection{KVCache Offloading}
\label{sec:bg-offload}

\noindent\textbf{Prefill-side offloading (prefix caching).}
To reduce prefill computation, production serving systems such as HiCache~\cite{hicache} and Mooncake~\cite{mooncake} offload reusable prompt KVCache to host DRAM, trading abundant host memory for accelerator compute.
When a new request shares a cached prefix with prior requests, the prefill instance loads the matched KVCache blocks directly from host DRAM instead of recomputing them, substantially lowering TTFT~\cite{strata, cachegen}.
Because prefix loading operates in bulk at block granularity and is throughput-oriented, disaggregated systems such as Mooncake aggregate host DRAM across both prefill and decode nodes into a logical distributed \emph{Prefix Pool}, indexed by prefix hashes under a centralized \emph{Prefix Master}, and rely on a transfer engine to batch cross-node block transfers over RDMA.

\noindent\textbf{Decode-side offloading (sparse offloading).}
On the decode side, offloading active KVCache to host DRAM relieves HBM capacity pressure and increases decode concurrency.
However, since PCIe bandwidth is typically one to two orders of magnitude lower than HBM bandwidth, transferring the full historical KVCache via PCIe on every decode step would severely degrade TPOT.
Recent systems such as HiSparse~\cite{hisparse}, ECHO~\cite{echo} and DittoCache~\cite{dittocache} overcome this barrier by combining host offloading with \emph{top-$k$ sparse attention}, which retrieves the KV of only a small subset of critical tokens per step.
Whereas earlier sparse attention methods were largely training-free~\cite{infinigen, arkvale, shadowkv, quest, h2o}, modern open-weight models such as DeepSeek-V3.2, GLM-5, and Kimi K3.1 Pro natively incorporate trainable sparse attention~\cite{deepseek-v32,glm5,kimi}, preserving accuracy while substantially reducing attention compute and KV-transfer overhead.
Because the selected top-$k$ tokens vary across layers and decode steps, each decode node still retains an active request's full KVCache in its local host DRAM (\emph{Sparse Pool}), managed by a per-node \emph{Sparse Manager}, while caching a working set in HBM and fetching misses on demand at fine token granularity on the decode critical path.

Prefill favors bulk, throughput-oriented block reads, whereas decode requires fine-grained, latency-sensitive token reads.
Driven by these contrasting access patterns, existing prefix caching and sparse offloading systems have evolved as independent, decoupled architectures tailored to conventional server clusters where software-managed inter-node RDMA typically incurs substantially lower bandwidth and higher latency than intra-node interconnects.

\subsection{Rack-Scale SuperPOD Architecture}
\label{sec:bg-superpod}

\begin{figure}[t!]
  \centering
  \includegraphics[width=0.48\textwidth]{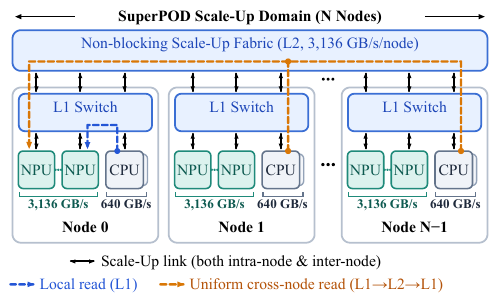}
  \caption{SuperPOD scale-up interconnect topology enabling uniform local and cross-node host DRAM access.}
  \label{fig:superpod-topo}
\end{figure}

However, modern large-scale LLM serving is increasingly deployed on rack-scale SuperPODs, such as Huawei CloudMatrix384~\cite{cloudmatrix384}, which fundamentally reshape this interconnect hierarchy.
As illustrated in Figure~\ref{fig:superpod-topo}, a SuperPOD connects NPUs and CPU-attached host DRAM across the entire rack via a unified, two-tier non-blocking scale-up fabric, such as \emph{Unified Bus} (UB), with global memory semantics.
Because intra-node and inter-node paths share the same high-bandwidth fabric, reading host DRAM on any remote node (\texttt{L1}$\rightarrow$\texttt{L2}$\rightarrow$\texttt{L1}) adds only a single fabric hop over a local read (\texttt{L1}), exposing rack-wide host DRAM as a uniform, globally addressable memory domain.

\subsection{Why Decoupled Designs Fall Short}
\label{sec:bg-problems}

\begin{figure}[t!]
  \centering
  \includegraphics[width=0.48\textwidth]{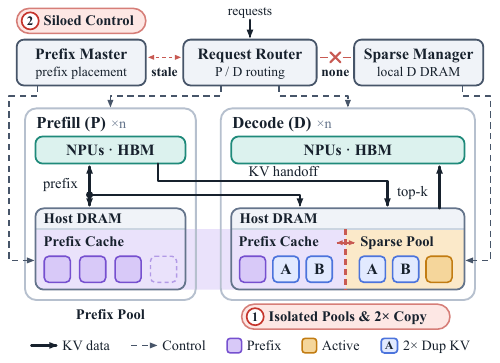}
  \caption{Existing prefix caching and sparse offloading with isolated memory pools and siloed control.}
  \label{fig:existing-problems}
\end{figure}

When deploying long-context serving on SuperPODs, current practice simply stacks existing prefix caching and sparse offloading systems such as Mooncake and HiSparse directly without rethinking their architecture, as shown in Figure~\ref{fig:existing-problems}: the distributed Prefix Pool spans host DRAM across prefill and decode nodes while sparse offloading remains confined to each decode node's local host DRAM, forcing static partitioning of decode host memory, and the \emph{Request Router}, \emph{Prefix Master}, and per-node \emph{Sparse Manager} continue to operate as isolated controllers.
Carrying this decoupled design onto a SuperPOD leads to three architectural limitations.

\begin{figure}[t]
  \centering
  \includegraphics[width=0.48\textwidth]{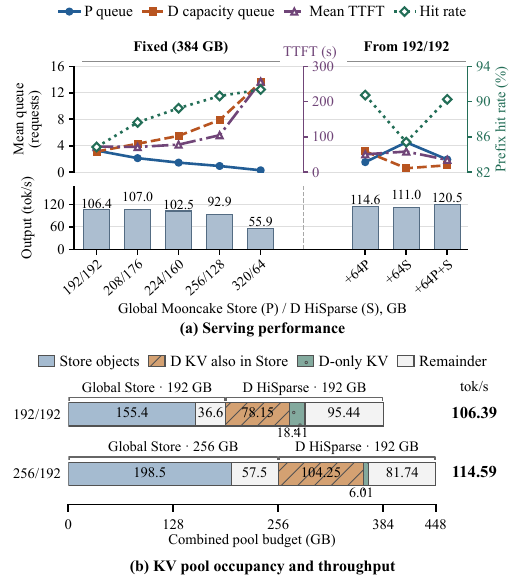}
  \caption{Host DRAM contention and KVCache duplication under combined prefix caching and sparse offloading.}
  \label{fig:mem-contention}
\end{figure}

First, deploying these isolated pools on a SuperPOD causes severe host memory contention and KVCache duplication.
In Figure~\ref{fig:existing-problems}~(\textbf{1}), the Prefix Cache and local Sparse Pool statically partition each decode node's host DRAM without sharing capacity or data; once a request enters decode, its prompt KVCache (blocks \texttt{A} and \texttt{B}) is duplicated in both pools.

To quantify this waste, we evaluate a combined Mooncake and HiSparse deployment serving GLM-5.2~\cite{glm52} (W4A8K8) in a 1P1D (TP16/EP16) setup on two 16-die Ascend~910C nodes, replaying the real-world AgentX trace~\cite{agentx} under a scaled 384~GB host DRAM budget (Figure~\ref{fig:mem-contention}(a)).
Static partitioning forces a strict zero-sum trade-off that cannot match dynamic demand: favoring the Prefix Pool improves prefix hits but starves decode capacity, stalling request admission behind decode queuing and thus nearly halving throughput while inflating TTFT, whereas adding memory simultaneously improves both metrics.
Breaking down steady-state occupancy (Figure~\ref{fig:mem-contention}(b)) reveals two compounding sources of waste: duplicated decode KVCache occupies 20.4\% of the total budget (80.9\% of active decode KVCache), while per-pool headroom reservations and unshareable quota remainders leave another 34.4\% idle, underutilizing over half of the memory.
Unifying both pools over the SuperPOD's shared host memory eliminates duplication and pool headroom, unlocking substantial capacity without adding hardware.

Second, pool isolation also causes existing deployments to discard decode-generated KVCache across multi-turn requests.
Because sparse offloading systems such as HiSparse disable the decode-side radix tree and never commit generated KVCache back to the Prefix Pool, follow-up turns must recompute prior outputs alongside newly added tokens.
Across AgentX multi-turn requests, discarded prior outputs account for 23.1\% of follow-up prefill tokens; we sample 64 consecutive turn pairs from the trace as a representative subset, where prior outputs similarly account for 23.8\%.
Replaying these pairs serially on the same GLM-5.2 setup shows that reusing prior outputs reduces mean NPU prefill compute by 21.1\% and TTFT by 12.4\%.
In long-output turns, such as 15,360 prior-output tokens plus 1,536 new tokens, discarding decode KVCache inflates NPU prefill compute by 9.85$\times$.

Third, existing deployments suffer from siloed control and scheduling on stale, incomplete state.
As shown in Figure~\ref{fig:existing-problems}~(\textbf{2}), the Request Router, Prefix Master, and per-node Sparse Manager operate independently: the router tracks prefixes via lagged asynchronous events~\cite{mooncake, dynamo} that miss recent writes and evictions, and it has zero visibility into each decode node's local Sparse Pool headroom.
This fragmented view causes duplicate prefill on shared prefixes~\cite{evolvinginfra, kvcompass}, avoidable queuing or eviction on memory-constrained decode nodes~\cite{llumnix, park}, and missed locality~\cite{preble, kvcompass, memserve}.

\begin{figure}[t]
  \centering
  \includegraphics[width=0.48\textwidth]{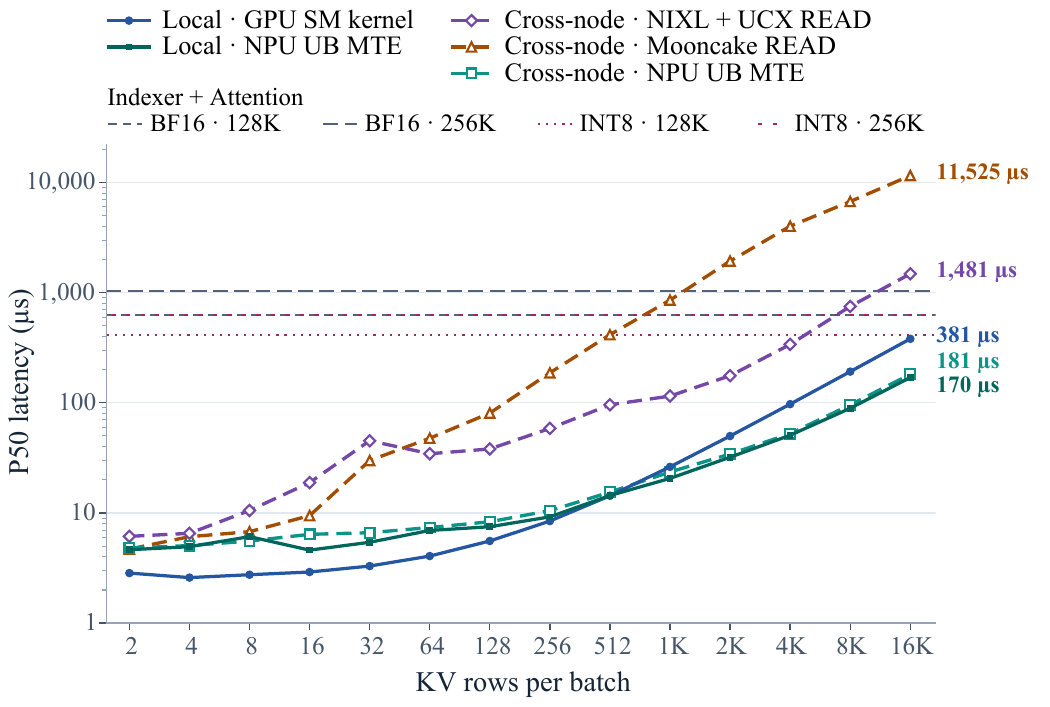}
  \caption{Per-token scattered host-DRAM-to-HBM read latency for local and cross-node paths on an RDMA cluster (H20) and a SuperPOD.}
  \label{fig:ub-latency}
\end{figure}

\para{Toward unified KVCache pooling on SuperPODs.}
These limitations stem from retaining a decoupled, dual-system architecture originally shaped by the asymmetric cross-node access of traditional RDMA clusters.
As shown in Figure~\ref{fig:ub-latency}, on an H20 RDMA cluster using NIXL's UCX backend~\cite{nixl-ucx}, cross-node per-token scattered reads are up to 15.9$\times$ slower than local reads and exceed single-layer sparse attention latency, due to RDMA software overheads and the trade-off between small-transfer latency and remote CPU gathering; on conventional clusters, confining active decode KVCache to local DRAM is therefore unavoidable.
On a SuperPOD, however, this asymmetry largely disappears: with its uniform, high-bandwidth scale-up fabric, cross-node scattered reads come within 1.07$\times$ of local latency at 16K tokens via direct device access over UB, 7--33$\times$ faster than H20 RDMA and well below single-layer sparse attention latency.

Continuing to apply RDMA-era pool isolation and siloed control on a SuperPOD is thus fundamentally mismatched with the underlying hardware.
Fully realizing a SuperPOD's uniform cross-node memory capability calls for a dedicated architecture built around a single, rack-wide \emph{unified KVCache pool}, where prefill and decode share prompt KVCache and reuse decode-generated KVCache in place under coordinated global scheduling.
Achieving this end to end requires more than hardware memory semantics alone, as existing host-driven transfer interfaces cannot sustain low-latency scattered access on the decode critical path; it demands co-designed cross-node KV management, device-side transport, and global scheduling, which we present as \sys in \S\ref{sec:design}.

\section{System Design}
\label{sec:design}

\noindent To address the host-memory waste, multi-turn KV recomputation, and control-plane fragmentation identified in \S\ref{sec:bg-problems}, \sys unifies prefix caching and decode-side sparse offloading over a single SuperPOD-wide memory pool.
Using global memory semantics over the SuperPOD fabric, \sys decouples centralized logical control from per-node physical execution so prefill and decode nodes share a single primary KV copy in place under real-time global coordination.

\subsection{System Overview}
\label{sec:overview}

\begin{figure}[t]
  \centering
  \includegraphics[width=0.48\textwidth]{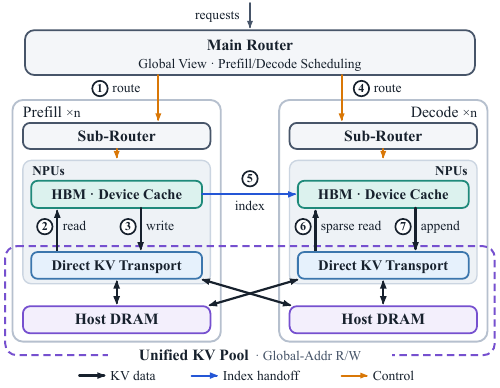}
  \caption{\sys{} architecture and request workflow.}
  \label{fig:overview}
\end{figure}

Figure~\ref{fig:overview} illustrates the overall architecture of \sys, which consists of four components.
At the bottom, the \texttt{Unified KV Pool} aggregates host DRAM across all prefill and decode nodes into a shared physical KV space with global-address access; by default, each KV segment is stored in place as a single primary copy, eliminating dual-pool duplication while enabling subsequent reuse of decode-generated KV.
At the top, the centralized \texttt{Main Router} merges request routing with global logical KV control, directly maintaining a real-time global view of KV placement, memory capacity, and P/D load while staying off the per-step decode data path. This unified view eliminates the staleness of asynchronous event synchronization from a separate KV master.
On each node, a local \texttt{Sub-Router} acts as the local management and transport entry point. It encapsulates physical-layer details, such as physical address mapping and request-boundary preparation, thereby offloading these tasks from the Main Router and preventing it from becoming a bottleneck.
Finally, \texttt{P/D Workers} execute inference on NPUs with HBM caches, while each node's NPU-resident \texttt{Direct KV Transport} engine performs one-sided, global-address KV movement between local or remote host DRAM and HBM over the SuperPOD fabric without traversing the peer node's transport layer.

\para{End-to-end request lifecycle.}
Figure~\ref{fig:overview} traces the seven-step execution flow of a request in \sys.
Upon arrival, the Main Router consults its real-time view of KV distribution and cluster load to select a prefill node, match reusable prefix segments, and acquire read protection~(\texttt{1}).
The prefill worker reads matched prefix segments directly from the Unified KV Pool~(\texttt{2}), computes the uncached suffix, and writes and publishes the newly generated prefix blocks into the pool~(\texttt{3}).
Upon prefill completion, because full P-to-D KV transfer is eliminated, the Main Router defers decode binding until this point and routes the request to a decode node based on real-time load and prefix affinity to improve cluster-wide load balance~(\texttt{4}), while prefill hands off only compact sparse KV indices to the decode worker at negligible transport overhead~(\texttt{5}).
During decode, the worker serves cache hits from its HBM Device Cache (which retains hot-token KV) and fetches top-$k$ misses in place from local or remote host DRAM via Direct KV Transport~(\texttt{6}), then appends newly generated KV locally to host DRAM~(\texttt{7}).
Upon request completion, the locally generated KV is promoted in place into the unified prefix pool for subsequent reuse, and all read references are released.

\para{Design challenges and roadmap.}
Realizing this design entails three challenges:
(1)~unifying block-level prefix sharing and token-level sparse access across nodes without making centralized metadata a data-path bottleneck (\S\ref{sec:design-pool});
(2)~supporting low-latency cross-node scattered transport and dynamic per-layer miss handling within static decode graphs (\S\ref{sec:design-transport}); and
(3)~coordinating P/D scheduling and capacity-aware placement over the global view while preserving per-node write headroom (\S\ref{sec:design-scheduling}).

\subsection{Unified KVCache Pool Management}
\label{sec:design-pool}

\begin{figure}[t]
  \centering
  \includegraphics[width=0.48\textwidth]{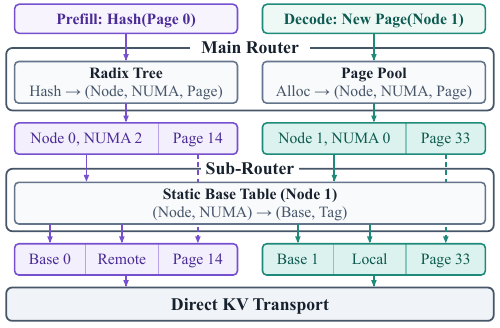}
  \caption{Two-tier address translation in \sys{}.}
  \label{fig:addr-translation}
\end{figure}

Unifying prefix caching and decode-side sparse offloading over a single cross-node pool requires a single in-place KV representation that reconciles block-level prefix deduplication with token-level scattered decode reads, while supporting copy-free multi-turn evolution and safe reclamation.
\sys achieves this through a uniform token page abstraction coupled with two-tier addressing: prefill matches and transfers prefixes at page granularity, while decode locates arbitrary top-$k$ tokens across nodes directly via page-table lookup and intra-page offset without format conversion or copying.
Across memory tiers, compact sparse retrieval indices (indexer keys) stay resident in HBM during decode for full-sequence top-$k$ selection, while bulky primary KV remains in pooled host DRAM for on-demand fetching, backed by a bounded on-device HBM cache for hot tokens.

To expose a real-time global view for scheduling (\S\ref{sec:design-scheduling}) without turning the centralized router into a data-path bottleneck, \sys splits metadata along the logical--physical boundary (Figure~\ref{fig:addr-translation}).
The Main Router tracks only logical state: the global prefix radix tree, per-node page pools, active reference counts, and capacity and load. Prefill queries the radix tree for prefix hits, while decode allocates new pages round-robin across multi-NUMA host DRAM segments from the page pool, with both paths yielding logical coordinates \texttt{(Node, NUMA, Page)}.
Each node's Sub-Router then translates \texttt{(Node, NUMA)} via a local \emph{Static Base Table} into a physical segment base and locality tag \texttt{(Base, Tag)} (\texttt{Local} or \texttt{Remote}), and installs \texttt{(Base, Tag, Page)} into a device-resident HBM page table. Keeping this table in HBM is necessary because all Direct KV Transport transfers are initiated directly by NPU compute cores (AI Cores).
Crucially, this translation and page-table update occur only at request boundaries and page-allocation events (alongside asynchronous prefix loading, boundary stitching, and index flushing); once decode starts, both routers step completely off the per-step critical path, leaving NPU kernels to dereference the HBM page table directly over the SuperPOD fabric (\S\ref{sec:design-transport}).

\begin{figure}[t]
  \centering
  \includegraphics[width=0.48\textwidth]{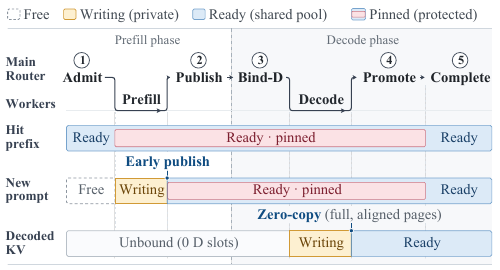}
  \caption{KV page lifecycle and in-place promotion.}
  \label{fig:kv-lifecycle}
\end{figure}

With cross-node logical addressing in place, Figure~\ref{fig:kv-lifecycle} traces how KV pages evolve across prefill, decode, and subsequent turns without full-KV copying between P and D nodes.
Upon admission~\ding{192}, the Main Router pins matched prefix pages to protect them from eviction until completion and allocates private pages for the uncached suffix.
As soon as prefill finishes, newly computed prompt pages are published early into the global radix tree~\ding{193} while remaining pinned until completion so concurrent requests can immediately reuse them; only then does the router bind a decode node and allocate local append pages~\ding{194}, avoiding idle D-side slot occupancy during prefill (\S\ref{sec:design-scheduling}).
Upon decode completion, rather than copying output KV back to prefill nodes or discarding it, \sys promotes locally generated KV \emph{in place} into the global prefix tree~\ding{195} and releases all read pins~\ding{196}, eliminating multi-turn recomputation.
All full, page-aligned primary KV pages require zero data movement; only unaligned boundary pages spanning the prompt--output or tail boundary are stitched asynchronously via DMA, alongside asynchronous flushing of the generated indexer keys from HBM to local DRAM so later turns reuse both primary KV and retrieval indices.

In-place promotion, however, scatters pages belonging to a single logical prefix across multiple nodes, such as prompt pages on a prefill node followed by promoted output pages on a decode node. This cross-node layout makes memory reclamation substantially more subtle than in a single-node radix cache.
When a node runs out of space, evicting its coldest local page can strike an \emph{internal} node of the global radix tree whose descendant subtrees reside on peer nodes.
To shield active prefixes from premature eviction, \sys propagates access timestamps upward along the ancestor chain on every prefix hit and pins all pages referenced by in-flight reads or writes.
When a node still needs to reclaim space (e.g., for local decode appends or once cross-node spillover in \S\ref{sec:design-scheduling} is exhausted), the Main Router evicts unpinned pages from that node's pool in LRU order.
Whenever an evicted page corresponds to an internal tree node, \sys lazily invalidates the orphaned cross-node subtrees and reclaims them asynchronously in the background, ensuring cross-node consistency without blocking the Main Router's critical path.

\subsection{Transport and Graph-Fused Execution}
\label{sec:design-transport}

\begin{figure}[t]
  \centering
  \includegraphics[width=0.48\textwidth]{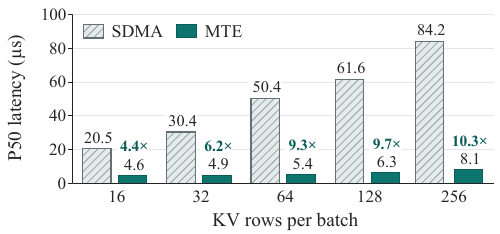}
  \caption{Cross-node scattered host-DRAM-to-HBM read latency: host-driven SDMA vs.\ device-side MTE.}
  \label{fig:sdma-vs-mte}
\end{figure}

Both prefix restoration and sparse decode require fine-grained, scattered transfers spanning multiple remote nodes, local NUMA host DRAM segments, and local HBM. In particular, sparse decode fetches a small, scattered set of top-$k$ tokens per layer and writes back newly generated KV.
Existing SuperPOD remote transfer interfaces, however, are host-driven, such as host-initiated SDMA batch copies.
As shown in Figure~\ref{fig:sdma-vs-mte}, in one-to-one cross-node host DRAM scattered reads across 16--256 KV rows per batch, host-driven SDMA incurs 20.5--84.2~$\mu$s P50 latency, which is 4.4--10.3$\times$ higher than device-side Memory Transfer Engine (MTE) at 4.6--8.1~$\mu$s. This gap reflects both host-side descriptor assembly, submission, and synchronization overheads and an intrinsic efficiency gap for fine-grained scattered reads. Moreover, host-driven transfers cannot be captured inside a static device execution graph, which is crucial to maintaining low kernel-launch overhead in latency-sensitive decoding.

\para{Device-side multi-base MTE primitive.}
MTE is an on-NPU hardware data-movement engine initiated directly by AI Cores over the SuperPOD's global memory semantics, bypassing host-side protocol stacks and descriptor assembly for minimal transfer overhead.
Building on this capability, \sys coordinates two transport engines by access topology and latency sensitivity: latency-sensitive, many-to-many scattered transfers across multiple nodes and segments are issued in a single launch via a device-side multi-base MTE primitive, whereas lightweight or latency-insensitive point-to-point and background maintenance copies use a host-side SDMA channel.
Rather than issuing separate transfers per memory segment, the multi-base MTE primitive takes device-resident segment base pointers (\texttt{Bases}) and row offsets (\texttt{Offsets}) covering remote host DRAM, local multi-NUMA DRAM segments, and local HBM.
In one kernel launch, parallel NPU cores resolve global addresses on device with zero host intervention and perform many-to-many fine-grained reads or writes across arbitrary nodes and memory layouts without intermediate staging, making the primitive graph-capturable.

Conversely, the host-side SDMA channel handles lightweight point-to-point index handoff and decode-side background pool maintenance, including unaligned tail-page stitching and post-request index flushing.
Issuing these background maintenance transfers asynchronously through SDMA avoids contending with NPU compute cores and protects online decode TPOT.

A graph-capturable transport primitive alone is insufficient for low TPOT.
Decode execution relies heavily on static device graphs to eliminate host launch overhead and host--device synchronization stalls, yet static graphs enforce fixed memory addresses, fixed tensor shapes, and zero CPU intervention during replay.
During decoding, owing to the input-dependent and a priori unknown nature of top-$k$ KV selection in sparse attention, the following three states vary dynamically across layers and decoding steps: the hit and eviction state of the bounded HBM cache, the mapping of logical pages across local and remote segments, and the exact subset and count of cache misses after filtering.
Returning any of these decisions to the CPU breaks graph replay, whereas padding every fetch to the fixed top-$k$ upper bound wastes substantial cross-node bandwidth on cache hits.

\para{Fixed-layout page table and in-graph cache management.}
\sys keeps these dynamic operations closed-loop on device under fixed addresses and tensor shapes.
Each decode worker pre-allocates a persistent, fixed-size HBM page table at a static address that indexes pages across all local and remote memory segments; at request boundaries (such as request switches or newly appended decode pages), the local Sub-Router translates logical coordinates and overwrites entries in place without tensor reallocation or graph recapture.
The bounded HBM cache is managed entirely in-graph using a scan-resistant \emph{probation-based LRU} policy that shields the active working set from one-off cold tokens.
Physical KV entries remain stationary in their HBM slots while only compact slot metadata is updated: exploiting an ordering invariant across the metadata table, fixed-shape device kernels perform hit lookup, probation-to-protected promotion, and victim selection via bounded-length partitioning and linear merging, avoiding dynamic linked lists and full sorting.

\begin{figure}[t]
  \centering
  \includegraphics[width=0.48\textwidth]{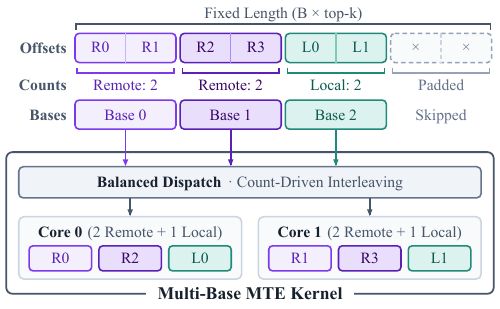}
  \caption{Count-driven multi-base MTE dispatch.}
  \label{fig:multibase-mte}
\end{figure}

\para{In-graph compaction and count-driven fetching.}
Efficiently fetching dynamic misses inside a static graph faces two coupled challenges.
First, because miss counts vary per layer, sizing transfers on the host breaks static graph replay, whereas fetching the full top-$k$ wastes bandwidth on hits.
Second, as shown in Figure~\ref{fig:superpod-topo}, a single local or remote host's link bandwidth (640~GB/s) is far below a node's aggregate NPU scale-up bandwidth (3,136~GB/s), and our evaluation (\S\ref{sec:eval}) confirms that single-host fetches are indeed bottlenecked by this per-host link limit.
While the flat, non-blocking SuperPOD fabric provides an opportunity to aggregate bandwidth across local and multiple remote hosts, realizing this aggregation requires preventing both local DRAM and any single remote host from becoming a bottleneck and maintaining this balance across every parallel NPU core; under naive task partitioning, cores assigned mostly local or single-host misses saturate one link early and stall the entire kernel.

As illustrated in Figure~\ref{fig:multibase-mte}, \sys resolves both challenges on device through per-segment compaction and count-driven dispatch.
An in-graph kernel first filters out cache hits and compacts valid misses into a fixed-length \texttt{Offsets} buffer (sized to $B \times \text{top-}k$) grouped by segment base across remote and local DRAM, emitting the exact valid \texttt{Counts} and corresponding \texttt{Bases} into device-resident tensors while leaving trailing slots padded.
The multi-base MTE kernel then reads these device-side \texttt{Counts} directly as its transfer bounds to skip padded slots and fetch only actual misses. It also uses the per-segment \texttt{Counts} for count-driven interleaving, dispatching local and remote host fetches evenly across every parallel NPU core.
This eliminates redundant transfers, avoids link and core bottlenecks, and unlocks aggregate multi-host bandwidth, writing misses directly into target HBM slots for sparse attention with zero CPU synchronization.

\subsection{Coordinated Scheduling and Placement}
\label{sec:design-scheduling}

In a disaggregated deployment over a unified KV pool, request scheduling and cluster-wide memory placement are tightly coupled: routing must balance compute queuing against prefix locality, while memory placement must utilize aggregate cluster host DRAM without starving local online writes.
Using the Main Router's real-time global view of prefix locations, per-node DRAM page states (free, active private, evictable prefix, pinned pages, and reserved write headroom), and in-flight P/D load, \sys coordinates P/D scheduling and prefix placement under a single control plane.

\para{Coordinated P/D scheduling.}
When admitting a request to prefill, the Main Router primarily balances each P node's real-time compute backlog (distinguishing full uncached-suffix computation from lightweight cached-prefix attention), while mildly favoring nodes with more local prefix hits under comparable load to reduce unnecessary cross-node fabric traffic and keep a session's newly appended prefix pages co-located.
To prevent long uncached prompts from causing head-of-line blocking, the waiting queue separates short and long uncached requests into two lanes, using aging to prevent starvation of long requests.
Because prefix KV remains in the unified pool rather than being pushed to a pre-selected decode instance, \sys defers decode binding until prefill completes, eliminating idle D-side slot occupancy during variable-length prefill.
At binding time, greedily routing all branches of a popular prefix to one D node would quickly exhaust its static-graph batch slots or HBM-resident sparse indexer capacity.
The Main Router therefore runs skew-guarded affinity binding (Algorithm~1, with $\Delta_s = 2$, $\delta_h = 15\%$ of indexer HBM, and $P_{\min} = 8$~pages by default) over eligible D nodes $\mathcal{D}$ with free slots, indexer HBM room, and local DRAM headroom.

\begin{figure}[t]
  \centering
  \footnotesize
  \setlength{\tabcolsep}{4pt}
  \renewcommand{\arraystretch}{1.15}
  \begin{tabular}{p{0.96\columnwidth}}
    \hline
    \textbf{Algorithm 1:} Skew-Guarded Affinity Decode Binding \\
    \hline
    \textbf{Input:} request $r$, capacity-eligible decode nodes $\mathcal{D}$ \\
    \textit{// Step 1: Exclude overloaded D nodes via load-skew guardrail} \\
    1:\hspace{0.4em}$s_{\min} \gets \min_{d \in \mathcal{D}} d.\texttt{slots}$;\quad $u_{\min} \gets \min_{d \in \mathcal{D}} d.\texttt{hbm}$ \\
    2:\hspace{0.4em}$\mathcal{D}_{\text{safe}} \gets \{\, d \in \mathcal{D} \mid d.\texttt{slots} \le s_{\min} + \Delta_s \;\land\; d.\texttt{hbm} \le u_{\min} + \delta_h \,\}$ \\
    \textit{// Step 2: Co-locate with resident KV, else pick lightest node} \\
    3:\hspace{0.4em}$\texttt{pages}(d) \gets r.\texttt{hit\_pages}(d) + r.\texttt{spilled\_pages}(d)$ \\
    4:\hspace{0.4em}\textbf{if} $\max_{d \in \mathcal{D}_{\text{safe}}} \texttt{pages}(d) \ge P_{\min}$ \textbf{then} \\
    5:\hspace{1.6em}\textbf{return} $\arg\max_{d \in \mathcal{D}_{\text{safe}}} \texttt{pages}(d)$ \\
    6:\hspace{0.4em}\textbf{return} $\arg\min_{d \in \mathcal{D}}\, (d.\texttt{hbm},\, d.\texttt{slots})$ \\
    \hline
  \end{tabular}
\end{figure}

\para{Headroom-preserving cross-node prefix spillover.}
In disaggregated deployments, prefill nodes generate bulk prompt KV rapidly whereas decode nodes generate tokens incrementally and often hold a large share of cluster host DRAM; confining new prefixes to local P DRAM would trigger premature eviction while peer nodes still have idle memory.
At the same time, because decode output lengths are unpredictable and cached prefixes can be pinned by in-flight reads, cross-node writes must not exhaust a peer node's space for ongoing local writes.
Using its global capacity view, \sys places newly generated prefill prefixes in three tiers before eviction. First, it allocates free pages on the local P node. Second, once local space is exhausted, it spills pages to free capacity above peer nodes' reserved headroom watermarks, preferring affinity D, other D, and then other P nodes, with spilled pages counted toward subsequent decode affinity. Finally, only when no free capacity remains above watermarks cluster-wide does \sys fall back to evicting cold, unpinned prefix pages (\S\ref{sec:design-pool}).

\section{Implementation Details}
\label{sec:impl}

\noindent We implement \sys atop SGLang~\cite{sglang} (PyTorch~\cite{pytorch}/torch-npu~\cite{torch_npu}, Ascend CANN~\cite{cann}) with custom Ascend~C operators ($\sim$29K LoC of Python and $\sim$10K LoC of Ascend~C; SGLang~v0.5.20, CANN~9.0.0, MemFabric~1.1.4).
Pool control, transport, and sparse offloading sit in Ascend backend modules hooked into SGLang's scheduler, model runner, attention, graph runner, and PD queues with 64/128-token pages, leaving default execution paths unchanged.

\para{Global memory pool, sharded writeback, and engine separation.}
Each node registers 8 NUMA-pinned DRAM segments via Ascend MemFabric Big Memory~\cite{memfabric} into a 64-bit Global Virtual Address (GVA) space with device-visible peer mappings.
Primary KV and indexer keys use a page-first, 8-NUMA-striped layout (\texttt{[page, layer, token, dim]}), so decode reads prompt KV over GVA while PD RDMA sends only indexer keys and metadata.
Prefill TP ranks shard suffix writes to avoid duplication and restore hit prefixes directly into native HBM (Ascend NZ 16-element tiles or flat MLA) without KV staging.
For cross-node prefix spillover, once local P headroom is exhausted, the Main Router allocates NUMA-striped pages above peer write watermarks---ranking eligible peers by affinity, role (D before P), and free DRAM share.
Prefill ranks install these remote page IDs and write suffix KV and indexer keys directly to remote GVA DRAM via the multi-base MTE kernel.
During decode, only attention-TP rank $L \bmod \mathrm{TP}_{\mathrm{attn}}$ writes layer~$L$ to local DRAM, while all ranks keep the current step's KV row in HBM.
To avoid AI Core contention, \sys separates engines: decode sparse transfers run on AIV cores via MTE, while host threads use MemFabric SDMA to stitch unaligned prompt tails into the first decode page and flush generated indexer keys to DRAM before freeing HBM slots.

\para{Main Router, lockstep Sub-Router, and safe reclamation.}
The Main Router runs a single-threaded Python \texttt{asyncio} loop for chained-hash prefix matching, bounded eviction (capping synchronous evictions at 4096 pages per pass while marking evicted internal tree entries orphaned and draining orphan subtrees and stale LRU entries at up to 256 entries per pass), and deferred decode binding over persistent ZeroMQ~\cite{zeromq} sockets with msgspec~\cite{msgspec}.
To keep TP ranks in lockstep without per-step device sync stalls, only rank~0 per DP group receives control frames each iteration and uses CPU collectives to broadcast commands and align completion status across ranks.
On prefill, a dedicated asynchronous RDMA worker tracks per-request transfer lifetimes so that in-flight transfers and migrated decode requests drain cleanly before freeing native pages or HBM.

\para{Ascend~C multi-base MTE gather kernel.}
Transport and cache kernels run in Ascend~C across all 48 AI Vector (AIV) cores per die, using asynchronous MTE DMA for all global-memory transfers to avoid scalar reads.
Each core caches the node's \emph{Static Base Table} (up to 256 entries, covering a 32-node, 8-NUMA pool) in on-chip Unified Buffer SRAM for binary-search translation.
Each core reads the compacted remote and local miss buckets in opposite order ($c$ vs.\ $47 - c$), balancing per-core load within one row without cross-core barriers.
A 32-row, double-buffered SRAM pipeline then reads each KV row once directly into paired MLA NoPE/RoPE HBM buffers with zero HBM workspace.

\para{Graph-captured LRU and indexer-group reuse.}
On Ascend static graphs (ACL Graph), unsupported metadata ops or dynamic control flow break replay or fall back to slow AI\_CPU execution.
\sys updates address-stable HBM page tables in place between replays and chains fixed-shape AIV kernels for slot lookup, probation LRU, bucketing, and gather over pre-allocated buffers, keeping each kernel within Unified Buffer SRAM while preserving single-graph replay without host synchronization.
Without sorting, the LRU kernels load age-ordered slot arrays into SRAM, compact hits to age~0, pick victims via prefix scan, and insert misses at the probation age.
A parallel tiled kernel then updates forward and reverse slot maps across AIV cores, while 256-token tile streaming and 64-byte cacheline-owner partitioning keep peak SRAM usage under 90\,KB and eliminate cross-core tearing without synchronization barriers.
For shared LightningIndexer groups whose layers select the same top-$k$ tokens, only the group leader runs lookup, LRU, bucketing, and packing; follower layers reuse its buckets and indices, amortizing metadata overhead.

\section{Evaluation}
\label{sec:eval}

\begin{figure*}[t]
    \centering
    \includegraphics[width=0.98\textwidth]{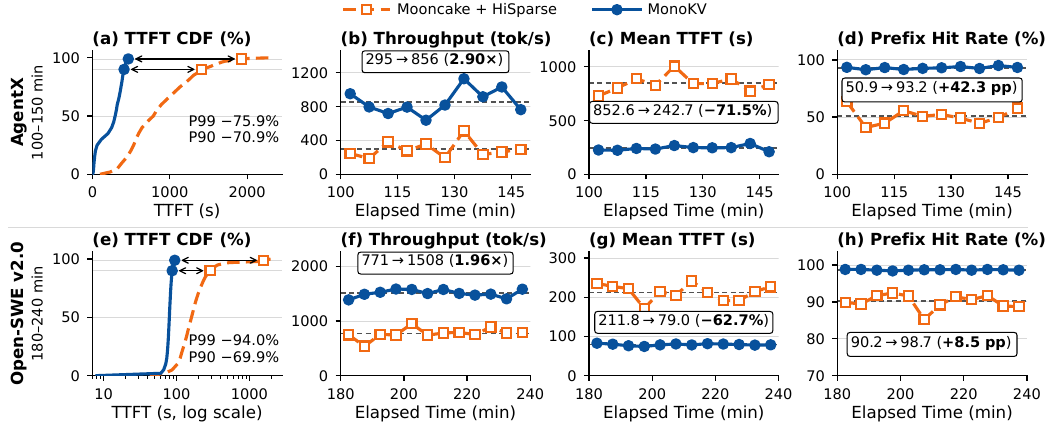}
    \caption{Steady-state end-to-end performance on 3P3D under AgentX ((a)--(d)) and Open-SWE v2.0 ((e)--(h)).}
    \label{fig:eval-e2e}
\end{figure*}

\noindent We measure how much \sys improves end-to-end throughput, latency, and effective KV capacity (\S\ref{sec:eval-e2e}).
We then examine its control plane's locality, metadata freshness, and scalability (\S\ref{sec:eval-control}).
For its data plane, we evaluate link utilization and in-graph caching (\S\ref{sec:eval-dataplane}).
Finally, we test whether the gains hold on larger clusters (\S\ref{sec:eval-scaling}).

\subsection{Experimental Setup}
\label{sec:eval-setup}

\para{Testbed and model.}
Experiments run on an Ascend 910C SuperPOD~\cite{cloudmatrix384} where each node has 16 NPU dies (64~GB HBM/die) and 8-NUMA host DRAM interconnected by the scale-up SuperPOD fabric.
Unless noted otherwise, each node contributes 512~GB of host DRAM; we denote a cluster with $m$ prefill (P) and $n$ decode (D) nodes as $m$P$n$D, using 3P3D (6 nodes, 96 dies, 3~TB DRAM) as our primary deployment.
All runs serve GLM-5.2~\cite{glm52} (W4A8) with DeepSeek Sparse Attention~\cite{deepseek-v32} up to 256K context (78 MLA~\cite{deepseekv2} layers, 21 shared LightningIndexer groups, top-$k = 2048$), occupying 95232~B of KV per token (89856~B primary KV and 5376~B indexer keys).
Using the best-performing parallelism configuration for each phase on our testbed, P nodes run DP2$\times$TP8 with EP16 (up to 4 sequences/DP, 8192-token chunked prefill~\cite{agrawal2024sarathi}), and D nodes run DP4$\times$TP4 with EP16 under static graphs up to batch size 20/DP (80 slots/node, which provides sufficient concurrency headroom so that batch size does not bottleneck either system) with a 4096-token ($2\times$ top-$k$) on-device HBM cache per sequence.

\para{Workloads.}
We replay two multi-turn coding-agent traces up to 256K tokens.
\texttt{AgentX}~\cite{agentx} (393 sessions, 68266 requests) replays fixed prompt trees open-loop; prefill dominates over short outputs, stressing cross-request prompt retention.
Open-SWE v2.0 (from \texttt{Open-SWE-Traces} v2.0~\cite{ahmad-etal-2026-open, nvidia2026openswetraces}; 2000 sessions, 132672 turns) runs closed-loop by appending each turn's live decode output and tool observations into the next prompt, making decode roughly half of accumulated KV.
On 3P3D, we replay AgentX with $c = 200$ concurrent sessions (spawning $\sim$260 in-flight requests via parallel subagent calls) for 150~min (100--150~min steady state) and Open-SWE v2.0 with $c = 280$ concurrent sessions for 240~min (180--240~min steady state), driving both well into full-pool eviction.

\para{Baseline and metrics.}
We compare \sys against the Ascend implementation of Mooncake~\cite{mooncake} and HiSparse~\cite{hisparse} (hereafter Mooncake+HiSparse), the representative production stack on Ascend SuperPODs combining cross-node prefix caching with native sparse decode offloading, under identical parallelism, batch limits, HBM cache size, and 512~GB/node host DRAM.
On 3P3D, Mooncake+HiSparse provisions 1.5~TB to Mooncake Store across the 3 P nodes and 1.5~TB to private HiSparse DRAM pools across the 3 D nodes (128~GB/DP, with a 20\% eviction watermark for decode growth).
This static split favors the baseline, since carving D-node DRAM out of HiSparse for Mooncake Store exacerbates D-capacity queuing and degrades throughput (\S\ref{sec:bg-problems}).
Unless noted otherwise, we report metrics over each workload's full-pool steady-state window.

\subsection{End-to-End Performance}
\label{sec:eval-e2e}

\para{Steady-state throughput, TTFT, and prefix hit rate.}
On AgentX (Figure~\ref{fig:eval-e2e}(a)--(c)), \sys improves output throughput by 2.90$\times$ over Mooncake+HiSparse, cuts mean and P99 TTFT by 71.5\% and 75.9\%, and sustains comparable mean TPOT (65.5 vs.\ 62.7~ms) at a 3.24$\times$ larger active decode batch.
On Open-SWE v2.0 (Figure~\ref{fig:eval-e2e}(e)--(g)), \sys improves output throughput by 1.96$\times$, cuts mean and P99 TTFT by 62.7\% and 94.0\%, and sustains comparable mean TPOT (81.4 vs.\ 74.6~ms) at a 2.10$\times$ larger active decode batch.
Because prefill is saturated in both systems (Table~\ref{tab:eval-queue}), end-to-end throughput gains come mainly from a higher prefix hit rate, which leaves less of each prompt for prefill to recompute.
On AgentX, single-copy pooling (\S\ref{sec:design-pool}) and cross-node spillover (\S\ref{sec:design-scheduling}) retain a larger prompt working set, raising the prefix hit rate from 50.9\% to 93.2\% (Figure~\ref{fig:eval-e2e}(d)) and reducing prefill recomputation by 86.2\%.
On Open-SWE v2.0, in-place promotion (\S\ref{sec:design-pool}) further extends this working set by promoting D-generated pages directly into the global prefix radix tree without P--D copying, raising the prefix hit rate from 90.2\% to 98.7\% (Figure~\ref{fig:eval-e2e}(h)) and reducing prefill recomputation by 86.6\%.
Mooncake+HiSparse instead leaves decode KV in private D pools and recomputes it on later turns.

\begin{figure*}[t]
  \centering
  \includegraphics[width=0.98\textwidth]{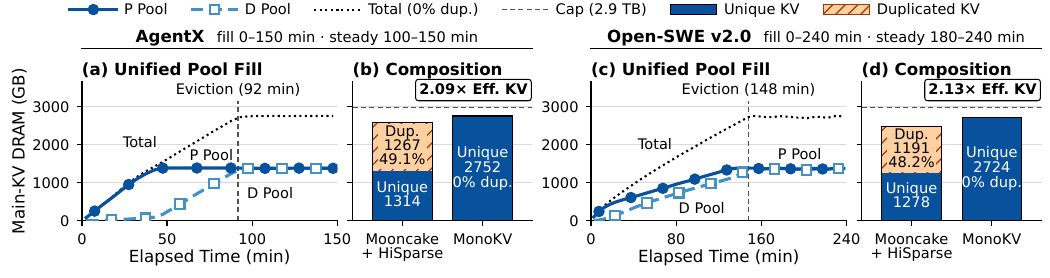}
  \caption{Unified pool fill and steady-state primary KV composition on 3P3D under AgentX and Open-SWE v2.0.}
  \label{fig:eval-pool}
\end{figure*}

\para{Pool utilization and KV deduplication.}
On AgentX (Figure~\ref{fig:eval-pool}(a)), \sys first fills the P pool, where most published prefixes originate, and then spills new prefixes to the D pool (\S\ref{sec:design-scheduling}), delaying first eviction from 28 to 92~min relative to Mooncake+HiSparse.
On Open-SWE v2.0 (Figure~\ref{fig:eval-pool}(c)), in-place promotion (\S\ref{sec:design-pool}) grows the D pool alongside P from $t = 0$ before P-to-D spillover balances both pools, delaying first eviction from 76 to 148~min.
In steady state (Figure~\ref{fig:eval-pool}(b,d)), Mooncake+HiSparse holds a second copy of every in-flight request's prompt KV in a private D-side HiSparse pool, so 49.1\% and 48.2\% of its occupied primary KV are P--D duplicates.
\sys keeps a single copy (0\% duplication) and retains 2.09$\times$ and 2.13$\times$ as much unique primary KV, counted as published pool pages.
The rest of its 3~TB pool holds indexer keys and in-flight write headroom.

\begin{table}[t]
  \centering
  \caption{Steady-state queued requests by stage.}
  \label{tab:eval-queue}
  \small
  \setlength{\tabcolsep}{4.5pt}
  \renewcommand{\arraystretch}{1.12}
  \begin{tabular}{lrrrr}
    \hline
    \textbf{System} & \textbf{P Wait} & \textbf{D-Cap} & \textbf{Handoff} & \textbf{Total} \\
    \hline
    \multicolumn{5}{l}{\emph{AgentX (100--150~min, $c = 200$)}} \\
    Mooncake+HiSparse & 139.8 & 66.8 & 26.2 & 232.7 \\
    \sys & 183.8 & 0.0 & 2.9 & 186.7 \\
    \hline
    \multicolumn{5}{l}{\emph{Open-SWE v2.0 (180--240~min, $c = 280$)}} \\
    Mooncake+HiSparse & 142.3 & 45.4 & 23.8 & 211.4 \\
    \sys & 146.4 & 0.0 & 3.6 & 150.0 \\
    \hline
  \end{tabular}
\end{table}

\para{Request queuing breakdown.}
Table~\ref{tab:eval-queue} counts requests waiting for D capacity (\emph{D-Cap}), for prefill (\emph{P Wait}), and for post-prefill D binding and KV transfer (\emph{Handoff}).
In Mooncake+HiSparse, a D node decodes only from its private DRAM, so every request needs a second, full-sequence KV copy there.
Because prefill output needs a destination, Mooncake+HiSparse must reserve this copy and thus bind D before prefill, which is a memory requirement rather than a routing choice.
These reservations last from P queuing through decoding and exhaust D memory, so 66.8 and 45.4 requests wait in D-Cap before entering P Wait.
The KV transfer holds another 26.2 and 23.8 requests in Handoff.
\sys has no second copy, as P writes primary KV once and every D node reads it in place (\S\ref{sec:design-pool}).
With no copy to reserve, \sys binds D only after prefill (\S\ref{sec:design-scheduling}), so requests take no D decode capacity while queuing or prefilling, and D-Cap is 0.0 throughout both prefill-bound runs.
Handoff sends only indexer keys (5.6\% of KV) and holds 2.9 and 3.6 requests.
P Wait is larger in \sys only because Mooncake+HiSparse keeps part of its pre-prefill queue in D-Cap; D-Cap and P Wait combined are smaller in \sys.
Its queue also drains faster, since prefill recomputes 86.2\% and 86.6\% less; in total, \sys queues 19.8\% and 29.0\% fewer requests.

\subsection{Control-Plane and Routing Analysis}
\label{sec:eval-control}

\begin{figure}[t]
  \centering
  \includegraphics[width=0.98\columnwidth]{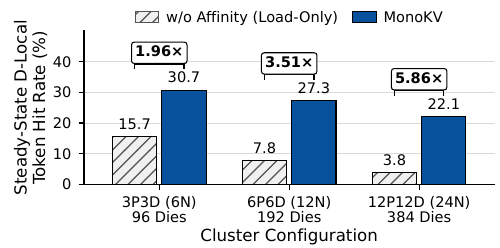}
  \caption{D-local DRAM hit rate (affinity ablation).}
  \label{fig:eval-r3}
\end{figure}

\para{Prefix-affinity routing.}
To isolate the locality gain of prefix-affinity routing (\S\ref{sec:design-scheduling}), we replay AgentX in trace-driven simulation past first eviction into a sustained steady-state window (180~min), comparing \sys against a placement-oblivious variant (\emph{w/o Affinity (Load-Only)}) across 3P3D, 6P6D, and 12P12D (96--384 dies).
Both variants share the same unified pool, cross-node spillover, and deferred decode binding, but Load-Only selects P/D nodes purely by load and free capacity without tracking where prefix pages reside.
Under Load-Only (Figure~\ref{fig:eval-r3}), prefix pages spread across all $N$ nodes and decode requests are bound independently of them, so the steady-state D-local token hit rate decays in proportion to $1/N$ (down to 3.8\% at 12P12D).
Conversely, \sys co-locates spilled pages and decode binding onto each request's affinity D node within bounded load skew, sustaining 22.1\%--30.7\% D-local hit rates (1.96$\times$--5.86$\times$ over Load-Only) while keeping 0\% duplication, 0.0 D-queued requests, and tight slot balance (CV 0.021--0.036).
With these local hits, each decode node also draws on its own 640~GB/s host link, which relieves contention on peer egress links (\S\ref{sec:eval-dataplane}).

\begin{figure}[t]
  \centering
  \includegraphics[width=0.98\columnwidth]{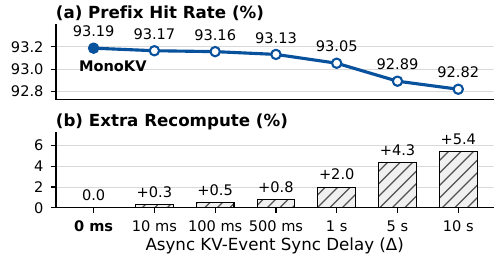}
  \caption{Impact of async KV-event sync delay ($\Delta$).}
  \label{fig:eval-r2}
\end{figure}

\para{Real-time global view vs.\ async event delay.}
External cache-aware routers (e.g., Mooncake Conductor~\cite{mooncake} and llm-d~\cite{llmd}) track prefix state via cross-process event streams, incurring visibility lags from uncongested ZeroMQ~\cite{zeromq} \texttt{PUB/SUB} ($\sim$10~ms) and batch/transfer completion at \texttt{PutEnd} (100~ms--1~s) to heartbeat/TTL recovery under backpressure (5--10~s).
Injecting publish and eviction visibility delays $\Delta$ up to 10~s on 3P3D across the 150~min AgentX trajectory (\S\ref{sec:eval-e2e}, Figure~\ref{fig:eval-r2}) hides up to 2.85M newly published suffix tokens in flight, lowering the prefix hit rate from 93.19\% ($\Delta = 0$, \sys, \S\ref{sec:overview}) to 92.82\% ($-$0.37~pp) and increasing prefill recomputation by +2.0\% at 1~s and +4.3\%--5.4\% at 5--10~s.

\begin{figure}[t]
  \centering
  \includegraphics[width=0.98\columnwidth]{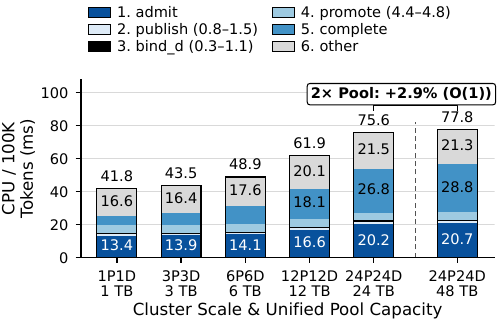}
  \caption{Main Router single-core CPU time by scale.}
  \label{fig:eval-r1}
\end{figure}

\para{Main Router overhead and scalability.}
Figure~\ref{fig:eval-r1} reports single-core Main Router CPU time per 100K prompt tokens on a SuperPOD host CPU under back-to-back zero-think-time AgentX stress (90~min, over 25K requests at 24P24D), scaling 24$\times$ from 1P1D (2 nodes, 32 dies, 1~TB pool) to 24P24D (48 nodes, 384 NPU chips / 768 dies, 24~TB pool), which spans an entire CloudMatrix384 SuperPOD~\cite{cloudmatrix384, xdeepserve} (the maximum scale-up domain).
Across this 24$\times$ expansion, prefix publication (\texttt{publish}), decode binding (\texttt{bind\_d}), and in-place promotion (\texttt{promote}) stay nearly flat, while admission (\texttt{admit}), completion cleanup (\texttt{complete}), and protocol/queue handling (\texttt{other}) grow modestly with the node set and in-flight table.
As a result, the total increases by a sublinear 1.81$\times$ (41.8 to 75.6~ms).
Doubling per-node capacity at 24P24D from 24 to 48~TB (4.33M to 8.66M pages) adds only 2.9\% CPU time (77.8~ms), confirming $O(1)$ physical page-pool management with respect to pool capacity, while live radix-tree entries grow 25.6$\times$ from 1P1D to 24P24D (85.4K to 2.19M pages) with near-flat prefix publication cost (1.5 to 1.2~ms).
Because the simulation executes our real Python Main Router directly on a SuperPOD CPU core, these timings reflect true router performance.
At 77.8~ms per 100K prompt tokens on 24P24D (48~TB), a single core can route up to 1.29~Mtok/s (15.3~req/s, given the $\sim$84K-token average prompt length).
Even if our measured 3P3D AgentX input throughput (62.3~ktok/s, \S\ref{sec:eval-e2e}) scales linearly by 8$\times$ to 498~ktok/s across 48 nodes, the Main Router uses only 38.8\% of one core (2.6$\times$ headroom), because it runs only at request boundaries while per-step decode executes off-path (\S\ref{sec:overview}).

\subsection{Data-Plane Breakdown}
\label{sec:eval-dataplane}

\begin{figure}[t]
  \centering
  \includegraphics[width=0.98\columnwidth]{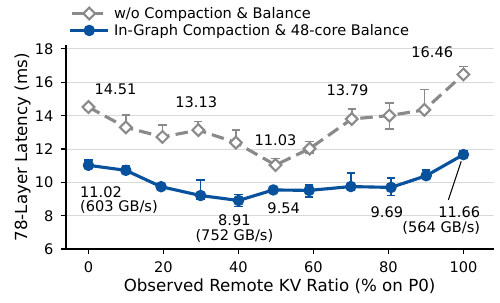}
  \caption{Sparse gather latency across remote ratios on 1P1D (batch 20, 128K).}
  \label{fig:eval-barrel}
\end{figure}

\para{Balanced multi-base MTE gather.}
We evaluate our device-side multi-base MTE gather (\S\ref{sec:design-transport}) on 1P1D using 20 non-overlapping 128K-token requests, sweeping P0's remote KV ratio from 0\% to 100\% in 10\% steps; D0 runs DP1$\times$TP16 at batch size 20 to avoid cross-DP MoE sync jitter while matching the per-die MLA gather load of DP4$\times$TP4 (20 requests/DP).
Using the same asynchronous DMA engine across 48 AIV cores/die, we compare \sys (\emph{In-Graph Compaction \& 48-core Balance}) against \emph{w/o Compaction \& Balance}, which statically splits all $20 \times 2048 = 40960$ candidate slots across cores.
Because the HBM cache filters $\sim$88.7\% of slots (leaving 6.45--6.70~GB/step of DRAM fetches across 16 dies), static partitioning wastes cycles scanning sparse masks and suffers 2--3$\times$ core stragglers from miss skew, whereas \sys compacts misses into local and remote buckets inside the 21-group address-preparation kernel ($\sim$2.1~ms/step) and balances both evenly across all 48 cores.
Across 0\%--100\% remote ratios (Figure~\ref{fig:eval-barrel}), \sys lowers 78-layer gather latency by 1.16--1.44$\times$ (1.34$\times$ mean).
At the single-host 0\% and 100\% endpoints, \sys shrinks the cross-node penalty from +13.5\% to +5.8\% and achieves 88.2\%--94.3\% of the 640~GB/s single-host CPU egress limit (\S\ref{sec:bg-superpod}).
It approaches this link limit even with fine-grained sparse gathers (1.1~KB/token per layer), not contiguous bulk transfers.
Under mixed placement (20\%--80\% remote), the uncompacted baseline stays straggler-bound below a single host's ceiling.
\sys instead aggregates P0 and D0 egress links simultaneously and reaches a U-shaped trough of 8.91~ms (752~GB/s) at 40\% remote, faster than even 0\% all-local access.

\begin{figure}[t]
  \centering
  \includegraphics[width=0.98\columnwidth]{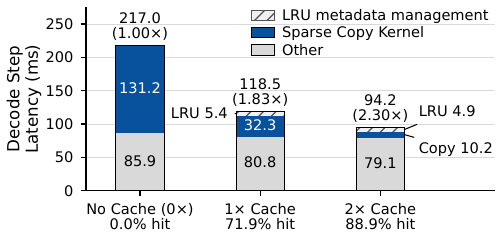}
  \caption{Decode step latency breakdown by cache size on 1P1D (50\% remote, batch 20, 128K).}
  \label{fig:eval-lru}
\end{figure}

\para{In-graph HBM caching.}
Reusing the 1P1D setup at 50\% remote placement, we evaluate the in-graph probation-based LRU HBM cache (\S\ref{sec:design-transport}) across \emph{No Cache ($0\times$)} (bypassing cache metadata and fetching all 2048 top-$k$ tokens/layer), \emph{$1\times$ Cache} (2048 slots or 175.5~MB/request, 4.08~GB/die with metadata), and \emph{$2\times$ Cache} (4096 slots or 351.0~MB/request, \sys default, totaling 7.69~GB/die).
This default occupies 12.0\% of each die's 64~GB HBM.
Figure~\ref{fig:eval-lru} breaks per-step decode latency into in-graph \emph{LRU metadata management}, the 78-layer \emph{Sparse Copy Kernel}, and \emph{Other} ($\sim$75~ms model compute plus address preparation).
$1\times$ Cache captures adjacent-step overlap (71.9\% hit, 1.83$\times$ step speedup); $2\times$ Cache further shields multi-step hot tokens from cold scans (88.9\% hit), shrinking transfer volume by 8.99$\times$ and copy latency by 12.86$\times$ to 10.2~ms.
Sharing metadata across the 21 indexer groups keeps in-graph LRU management at just 4.9~ms for $2\times$ (5.2\% of the step, faster than $1\times$ due to fewer miss updates).
Overall, $2\times$ Cache lowers per-step decode latency by 2.30$\times$ over $0\times$ to 94.2~ms (lifting end-to-end single-node throughput from 91.8 to 210.2~tok/s).

\subsection{Cluster Scaling}
\label{sec:eval-scaling}

\begin{table}[t]
  \centering
  \caption{Steady-state scaling on Open-SWE v2.0 (180--240~min; Out: tok/s, TTFT: s, TPOT: ms, KV: GB).}
  \label{tab:eval-scaling}
  \footnotesize
  \setlength{\tabcolsep}{2.2pt}
  \renewcommand{\arraystretch}{1.12}
  \begin{tabular}{@{}lrrrrr@{}}
    \hline
    \textbf{System} & \textbf{Out} & \textbf{Hit\%} & \textbf{TTFT (M/P99)} & \textbf{TPOT} & \textbf{Uniq.\ KV} \\
    \hline
    \multicolumn{6}{@{}l@{}}{\emph{3P3D (6 nodes, 96 dies, 3~TB DRAM, $c = 280$)}} \\
    Mooncake+HiSparse & 770.6 & 90.2 & 211.8/1574.8 & 74.6 & 1278 \\
    \sys & 1507.7 & 98.7 & 79.0/94.5 & 81.4 & 2724 \\
    \hline
    \multicolumn{6}{@{}l@{}}{\emph{4P4D (8 nodes, 128 dies, 4~TB DRAM, $c = 360$)}} \\
    Mooncake+HiSparse & 1037.0 & 90.9 & 203.2/1650.3 & 73.5 & 1704 \\
    \sys & 1997.9 & 98.8 & 76.9/95.1 & 81.2 & 3617 \\
    \hline
    \sys (4P4D/3P3D) & 1.33$\times$ & +0.1~pp & $-$2.7\%/+0.6\% & $-$0.2~ms & 1.33$\times$ \\
    \hline
  \end{tabular}
\end{table}

Finally, we scale closed-loop Open-SWE v2.0 from 3P3D (3~TB DRAM, $c = 280$) to 4P4D (4~TB DRAM, $c = 360$), expanding cluster compute and memory by 1.33$\times$ alongside client concurrency to evaluate both relative gains and horizontal scalability (Table~\ref{tab:eval-scaling}).
At 4P4D steady state, \sys preserves nearly the same margins over Mooncake+HiSparse as on 3P3D, with 1.93$\times$ output throughput (1.94$\times$ QPS), 2.12$\times$ unique primary KV, and 62.2\%/94.2\% lower mean/P99 TTFT.
Under the scaled cluster and client load, Mooncake+HiSparse remains constrained by isolated dual-pool P--D duplication (48.2\% of occupied primary KV), lower prefix hit rate from unpromoted decode KV, and persistent D-capacity stalls (57.8 waiting requests).
Across the 1.33$\times$ hardware expansion from 3P3D to 4P4D, \sys scales unique primary KV with 99.6\% linear scaling efficiency and steady-state output throughput at 99.4\% linear efficiency (99.8\% for input throughput).
Moreover, scaling out across more P and D nodes introduces no service-level degradation.
\sys holds prefix hit rate, mean and P99 TTFT, and mean TPOT essentially flat under a 1.30$\times$ larger active decode batch (157.5 vs.\ 121.0 requests) with 0.0 D-capacity waits throughout the 4-hour run.

\section{Related Work}
\label{sec:related}

\para{Unified and pooled KVCache systems.}
Beyond RDMA-backed prefix pools~\cite{mooncake, lmcache} (\S\ref{sec:bg-offload}), Beluga~\cite{beluga} and TraCT~\cite{tract} pool KVCache over CXL shared memory, while LoongServe~\cite{loongserve} shards long-context KV across peer accelerators.
Recent systems also connect sparse decoding to shared pools.
OasisKV~\cite{oasiskv} stages predicted blocks from remote prompt KV in decode-side host DRAM, whereas SAC~\cite{sac} places each request's KV on one CXL device for per-layer top-$k$ reads.
For multi-turn reuse under PD disaggregation, MemServe~\cite{memserve} copies decode-generated KV back to prefill nodes.
\sys unifies prefix reuse and sparse decoding over a SuperPOD-wide host-memory pool, allowing both phases to share primary KV pages and retain decode-generated KV for subsequent reuse.

\para{KV-aware request routing and scheduling.}
Orca~\cite{orca} reserves KV memory for the maximum length of a request when it admits the request.
Llumnix~\cite{llumnix} migrates running requests together with their KV caches to rebalance load and reduce fragmentation.
For cache-aware routing, Parrot~\cite{parrot} co-locates requests that share a prompt prefix on one engine, Preble~\cite{preble} and Mooncake~\cite{mooncake} weigh prefix locality against worker load, and KVCompass~\cite{kvcompass} locates reusable prefixes across workers.
\sys integrates KV allocation and request scheduling in a unified control plane, coordinating data and task placement using a shared global view of locality, memory capacity, and worker load.

\para{KV cache management on supernodes.}
Supernodes such as NVIDIA GB200~NVL72~\cite{gb200} and Huawei CloudMatrix384~\cite{cloudmatrix384} interconnect dozens to hundreds of accelerators over a high-bandwidth fabric.
On CloudMatrix384, xDeepServe~\cite{xdeepserve} runs attention and MoE experts on separate NPUs.
CloudMatrix-Infer~\cite{cloudmatrix384} pools host DRAM over UB through the Elastic Memory Service (EMS)~\cite{ems} and stores the KV of earlier requests there for prefix reuse.
The KV of a running request stays outside the pool, and CloudMatrix-Infer copies it in full from prefill NPUs to decode NPUs.
\sys uses the SuperPOD fabric to unify reusable prefixes and active decoding KV in one host-memory pool, eliminating full P-to-D KV transfers.
\section{Conclusion}
\label{sec:conclusion}
\noindent \sys is a SuperPOD-native unified KVCache pool for prefill and sparse decoding.
By exploiting low-latency cross-node memory access, \sys integrates shared KV management, device-driven execution, and coordinated scheduling to reuse primary KV across phases and requests.
Evaluations on multi-turn workloads show that \sys increases effective KV capacity, reduces TTFT, and improves throughput at comparable TPOT under the same hardware and memory budgets.

\bibliographystyle{plain}

{\raggedright
\bibliography{refs}
}

\end{document}